\documentclass[a4paper,USenglish,cleveref,autoref,thm-restate]{lipics-v2021}

\usepackage{booktabs}
\usepackage{placeins}
\usepackage{algorithm}
\usepackage[noend]{algpseudocode}
\usepackage{etoolbox}
\makeatletter
\ifdefined\internallinenumberpar
  \newif\ifALG@emptyline
  \patchcmd{\ALG@doentity}{\item[]\nointerlineskip}{\item[]\nointerlineskip\global\ALG@emptylinetrue}{}{\PackageError{main}{Patching \string\ALG@doentity\space failed}{}}
  \patchcmd{\internallinenumberpar}{\c@internallinenumbers\prevgraf}{\c@internallinenumbers\prevgraf
    \ifALG@emptyline\advance\c@internallinenumbers\m@ne\global\ALG@emptylinefalse\fi}{}{\PackageError{main}{Patching \string\internallinenumberpar\space failed}{}}
\fi
\makeatother

\newcommand{\R}{\mathbb{R}}
\newcommand{\eps}{\varepsilon}
\DeclareMathOperator{\MEB}{MEB}
\DeclareMathOperator{\OPT}{OPT}
\DeclareMathOperator{\cost}{cost}
\DeclareMathOperator{\radius}{radius}
\DeclareMathOperator{\conv}{conv}
\DeclareMathOperator{\tp}{top}
\newcommand{\ip}[2]{\langle #1,#2\rangle}
\newcommand{\Split}{\textup{\textsc{Split}}}
\newcommand{\Sweep}{\textup{\textsc{Sweep}}}
\newcommand{\polylog}{\operatorname{polylog}}
\newcommand{\MSR}[1]{\textup{$#1$\textsc{-MinSumRadius}}}

\title{Faster Sum-of-Radii Clustering with Few Balls}
\titlerunning{Faster Sum-of-Radii Clustering with Few Balls}

\author{Guilherme D. da Fonseca}
{LIS, Aix-Marseille Université \and \url{https://pageperso.lis-lab.fr/guilherme.fonseca/}}
{}
{https://orcid.org/0000-0002-9807-028X}
{}

\author{Yan Gerard}
{LIMOS, Université Clermont Auvergne \and \url{https://yangerard.wordpress.com/}}
{}
{https://orcid.org/0000-0002-2664-0650}
{}

\authorrunning{G. D. da Fonseca and Y. Gerard}
\Copyright{Guilherme D. da Fonseca and Yan Gerard}



\category{}
\relatedversion{}

\acknowledgements{}

\hideLIPIcs

\begin{document}
\nolinenumbers

\maketitle

\begin{abstract}
In the \MSR{k} problem, we must cover $n$ points in $\R^d$ by $k$ balls with arbitrary centers, minimizing the sum of the radii.
We give an algorithm that, for every fixed $k$, runs in $\widetilde{O}(n^{k-1})$ time in the plane and in $O(n^{k-\delta})$ time in $\R^d$ for fixed $d$, for every $\delta<1/(\lceil d/2\rceil+1)$.
This matches the SoCG~2024 bounds for $k=2$ in $\R^d$ and for $k=3$ in the plane, and improves on the best bounds we know, at least $n^{d(k-2)}$, for all other $k\ge3$ and $d\ge2$.
The algorithm splits the points recursively by hyperplanes orthogonal to the at most $d+1$ directions from the center of the minimum enclosing ball to its support points.
Our analysis replaces the case analysis for three disks in the SoCG~2024 paper by a short proof of a weaker statement that holds for every $k$ and~$d$.
With additional pruning rules, an implementation solves planar \MSR{5} instances with $3\,000$ points in $5$ planted clusters in less than $0.1$ seconds, and its running time, averaged over our instance families, grows about linearly in $n$.
\end{abstract}


\section{Introduction}\label{sec:intro}

\begin{figure}[t]
  \centering
  \includegraphics{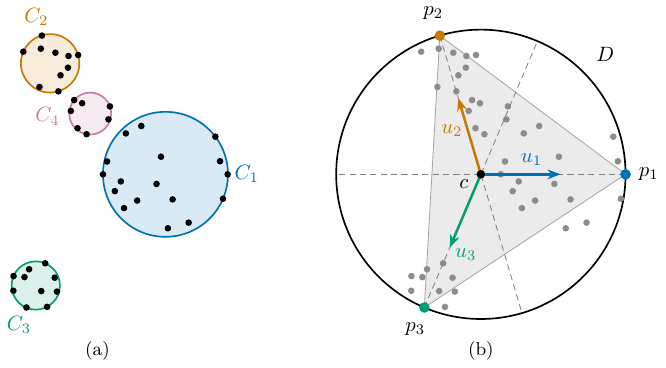}
  \caption{(a) A set of points and an optimal solution of \MSR{4}.
  (b) The minimum enclosing disk $D$ (center~$c$, radius $r=1$), its support points $p_1,p_2,p_3$, and the directions $u_i=(p_i-c)/r$.
  The support points lie in three different clusters, the hardest case in the analysis of~\cite{AbrahamsenBMNT24}.}
  \label{fig:instance}
\end{figure}

Given a set $P$ of $n$ points in $\R^d$ and an integer $k$, the \MSR{k} problem, also called min-sum-radii clustering, asks for a partition of $P$ into clusters $C_1,\dots,C_m$ with $m\le k$ that minimizes $\sum_j \radius(C_j)$.
Here $\radius(C)$ is the radius of the minimum enclosing ball of~$C$; see \cref{fig:instance}(a).
Equivalently, we cover $P$ by $k$ balls with arbitrary centers and minimize the sum of their radii.
In the plane, we call the balls disks.

\subparagraph*{Previous work.}
Let $D$ be the minimum enclosing ball of $P$, with center $c$ and radius~$r$.
Its \emph{support points} $p_1,\dots,p_t$, with $t\le d+1$, are points of $P$ on the boundary of $D$ whose convex hull contains~$c$, and $u_i=(p_i-c)/r$ is the unit vector from $c$ to~$p_i$; see \cref{fig:instance}(b).
In the plane there are at most three support points.

For $k=2$ in $\R^d$, and for $k=3$ in the plane, the fastest algorithms are given in~\cite{AbrahamsenBMNT24}.
Its authors showed that, in these cases, some hyperplane orthogonal to some $u_i$ separates one optimal cluster from the others~\cite[Lemmas~5, 6, and~9]{AbrahamsenBMNT24}.
Each direction gives only $n-1$ combinatorially different hyperplanes.
A sweep along each direction finds the best one, using a dynamic data structure~\cite{Eppstein92,AgarwalM95} that maintains the minimum enclosing balls of the two sides as points cross the hyperplane.
In the plane, this yields \MSR{2} in $O(n\polylog n)$ time and \MSR{3} in $O(n^2\polylog n)$ time.
In $\R^d$ for fixed $d\ge 3$, the separator lemma for $k=2$ yields \MSR{2} in $O(n^{2-\delta})$ time, for every fixed $\delta<1/(\lceil d/2\rceil+1)$, where the constant depends on~$\delta$.
They solve \MSR{3} only in the plane.
Their proof for $k=2$ is a projection argument along one diameter of~$D$.
Their proof for $k=3$ is much longer: when $p_1,p_2,p_3$ lie in three different clusters, as in \cref{fig:instance}(b), a two-page case analysis uses trigonometry to show that three disks must have radii summing to at least~$r$.
They ask whether the structure extends to general~$k$, and whether \MSR{3} can be solved efficiently in higher dimensions.

For larger fixed~$k$, we are aware of two generic approaches; the bounds that they give are our own accounting.
The first enumerates candidate balls.
In the plane, every cluster disk is determined by at most three points, so there are $O(n^{3k})$ candidate $k$-tuples of disks.
This is observed in a note added in proof to~\cite{CapoyleasRW91}, which credits the idea to Drezner's work on the $k$-center problem~\cite{Drezner84pcentre}.
Enumerating $k-3$ disks and covering the rest with the \MSR{3} algorithm of~\cite{AbrahamsenBMNT24} gives $O(n^{3k-7}\polylog n)$ time for $k\ge 4$.
In $\R^d$ for fixed $d\ge 3$, every cluster ball is determined by at most $d+1$ points, and enumerating $k-2$ balls and covering the rest with the \MSR{2} algorithm of~\cite{AbrahamsenBMNT24} gives $O(n^{(d+1)(k-2)+2-\delta})$ time for $k\ge 3$.
Similarly, a covering axis-parallel square can be shifted until points lie on its left and bottom sides, and a third point fixes its side length, so there are $O(n^3)$ candidate squares.

The second approach is faster.
It rests on a covering theorem of Goodman and Goodman~\cite{GoodmanG45}: if no hyperplane disjoint from a family of balls in~$\R^d$ separates the family into two non-empty parts, then a single ball whose radius is the sum of their radii contains all of them.
So if a clustering of a set $Q$ costs less than the radius of the minimum enclosing ball of~$Q$, then a hyperplane avoiding $Q$ separates its clusters into two non-empty groups.
The algorithm tries each of the $O(n^d)$ combinatorially distinct hyperplanes and each division of the budget between the two sides, and recurses, with the algorithms of~\cite{AbrahamsenBMNT24} for up to three disks in the plane and two balls in~$\R^d$ as base cases.
This gives $O(n^{2k-4}\polylog n)$ time in the plane for $k\ge4$, and $O(n^{d(k-2)+2-\delta})$ time in~$\R^d$ for $k\ge3$.
For squares, a theorem of Bezdek and Lángi~\cite{BezdekL16} plays the same role and gives $O(n^{2k-4}\log n)$ time for $k\ge4$.

\subparagraph*{Our results.}
Our main result is an algorithm for every fixed~$k$ in any fixed dimension.

\begin{theorem}\label{thm:main}
For every fixed $k\ge 2$, \MSR{k} on $n$ points can be solved
\begin{enumerate}[(i)]
\item in $\R^2$ in $O(n^{k-1}\log^2 n\log^2\log n)$ expected time, or $O(n^{k-1}\log^4 n)$ deterministic time.
\item in $\R^d$ for fixed $d\ge3$ in $O(n^{k-\delta})$ time, for every fixed $\delta<1/(\lceil d/2\rceil+1)$.\end{enumerate}
An optimal clustering, not just its cost, can be reported within the same time.
\end{theorem}

For $k=2$ in $\R^d$, and for $k=3$ in the plane, \cref{thm:main} matches the bounds of~\cite{AbrahamsenBMNT24}, with a shorter proof of the structure behind them.
For every $k\ge4$ in the plane, it improves the $O(n^{2k-4}\polylog n)$ bound obtained from separating lines to $O(n^{k-1}\polylog n)$.
In $\R^d$, it improves the bound $O(n^{d(k-2)+2-\delta})$ for every $k\ge3$.
The same approach gives an $O(n\log n+n^{k-1})$-time algorithm for the rectilinear variant with axis-parallel squares (\cref{rem:squares}).
\Cref{tab:results} summarizes the bounds.

\begin{table}[t]
\centering
\caption{Exact algorithms for \MSR{k} with arbitrary centers, for fixed $k$, $d$, and $\delta<1/(\lceil d/2\rceil+1)$.
``Separating lines/hyperplanes'' is our own accounting of the second approach in \emph{Previous work}.
Planar bounds for disks are expected, with $\Lambda=\log^2 n\log^2\log n$; deterministically, $\Lambda=\log^4 n$.}
\label{tab:results}
\renewcommand{\arraystretch}{1.15}
\begin{tabular}{lll}
\toprule
setting & previous & this paper\\
\midrule
plane, $k=2$ & $O(n\Lambda)$ \cite{AbrahamsenBMNT24} & same (new proof)\\
plane, $k=3$ & $O(n^2\Lambda)$ \cite{AbrahamsenBMNT24} & same (new proof)\\
plane, $k\ge 4$ & $O(n^{2k-4}\Lambda)$ (separating lines + \cite{AbrahamsenBMNT24}) & $O(n^{k-1}\Lambda)$\\
$\R^d$, $d\ge3$, $k=2$ & $O(n^{2-\delta})$ \cite{AbrahamsenBMNT24} & same (new proof)\\
$\R^d$, $d\ge3$, $k\ge 3$ & $O(n^{d(k-2)+2-\delta})$ (separating hyperplanes + \cite{AbrahamsenBMNT24}) & $O(n^{k-\delta})$\\
squares, $k=2$ & $O(n\log n)$ \cite{AbrahamsenBMNT24} & same\\
squares, $k=3$ & $O(n^2\log n)$ \cite{AbrahamsenBMNT24} & $O(n^2)$\\
squares, $k\ge 4$ & $O(n^{2k-4}\log n)$ (separating lines + \cite{AbrahamsenBMNT24}) & $O(n^{k-1})$\\
\bottomrule
\end{tabular}
\end{table}

\subparagraph*{Techniques.}
Recall that $D$ is the minimum enclosing ball of $P$, with center $c$ and radius~$r$, and that $u_i$ is the unit vector from $c$ to the support point~$p_i$ of~$D$.
We prove the Split Lemma (\cref{lem:split}) for arbitrary $k,d$: if a clustering of $P$ costs less than~$r$, then some hyperplane orthogonal to one of the directions $u_i$ splits its clusters into two non-empty groups, and no cluster crosses the hyperplane (\cref{fig:projections}).
It is similar to the lemmas in~\cite{AbrahamsenBMNT24} for $k=2$ or $k=3,d=2$.
An optimal clustering either costs exactly~$r$, and then $\{P\}$ is optimal too, or it costs less than~$r$, and then the Split Lemma applies to it.
Applied recursively, the Split Lemma shows that every optimal solution with the fewest clusters is obtained by a hierarchy of such cuts (\cref{fig:recursion}).
Each direction gives only $n-1$ combinatorially different cuts, so a recursive algorithm can try them all, with the \MSR{2} algorithm of~\cite{AbrahamsenBMNT24} as the base case.
This gives $O(n^{k-2}\,T_2(n))$ time, where $T_2(n)$ is the running time of that base case.

The Split Lemma follows from a Projection Lemma (\cref{lem:projection}).
For $k=2$, the proof in~\cite{AbrahamsenBMNT24} projects the two cluster disks onto a diameter of~$D$ whose endpoints lie in different clusters: if the radii sum to less than~$r$, the projections cannot cover the diameter, so they leave a gap.
With more clusters, the projections onto a single diameter need not cover it, so we use all support directions.
Suppose that, in a direction~$u_i$, the projections of the cluster balls form an interval.
A one-dimensional lemma from~\cite{GoodmanG45} (\cref{lem:interval}) shows that the top of this interval lies at most $\sum_j\rho_j$ above the \emph{weighted center}, the average of the ball centers weighted by their radii~$\rho_j$, in that direction.
The top is at height at least~$r$ above~$c$, because the support point $p_i$ lies in some cluster.
Since $c$ lies in the convex hull of the support points, the weighted center is not above~$c$ in some direction~$u_i$, and if the projections form an interval there, then $\sum_j\rho_j\ge r$.
Hence, if a clustering costs less than~$r$, then in some direction the projections of its cluster balls leave a gap, and a hyperplane through the gap splits the clusters.
The covering theorem of~\cite{GoodmanG45} gives a separating hyperplane in an unknown direction, which leaves $O(n^d)$ candidate hyperplanes; our directions leave only $O(n)$.

\begin{figure}[t]
  \centering
  \includegraphics{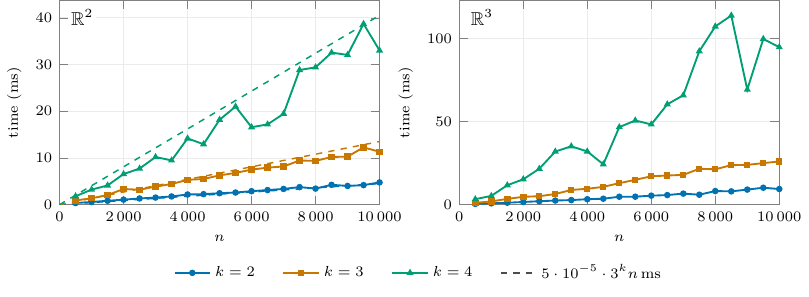}
  \caption{Running time against~$n$, with all pruning rules, on instances with $k$ planted clusters: geometric mean over four families of the median over five instances (\cref{sec:experiments}).}
  \label{fig:intro_time}
\end{figure}

\subparagraph*{Practical performance.}
For small fixed~$k$, our algorithm is efficient in practice, and we implemented it in C++ in the plane and in~$\R^3$ (\cref{sec:experiments}).
Its geometric predicates are exact, but the radii are floating-point numbers, so the output is optimal up to the rounding of the radii.
The recursion considers every cut along every support direction, but most cuts cannot lead to an optimal solution, and branch and bound discards them without changing the result.
The most effective lower bound is again a projection argument.
If $a$ balls cover a set $X$, then their projections onto a line leave at most $a-1$ gaps, so their radii sum to at least half of what remains of the width of the projection of $X$ after removing its $a-1$ largest gaps.
Along each support direction, this bound can be evaluated for all prefixes and suffixes, in close to linear time in practice.
One further pruning rule uses that the optimum is monotone under inclusion, and another passes to each recursive call the threshold above which its value is not needed.
A last rule restricts the cuts: by a quantitative version of the Split Lemma, a clustering much cheaper than one ball leaves a wide gap along some support direction, so only the cuts at wide gaps between consecutive points are needed.
For $k=4$ and $k=5$, this rule makes the implementation about $15$ and $100$ times faster.
With all rules, on our instances with $k$ planted clusters in the plane, the running time is about linear in~$n$ (\cref{fig:intro_time}), roughly $5\cdot10^{-5}\cdot3^k n$\,ms, whereas the worst-case bound on the expected running time of the implementation is $O(n^k)$.
The median running time is below $0.6$\,s for $k=2$ and $n=10^6$, below $0.12$\,s for $k=3$ and $n=10^5$, and below $0.1$\,s for $k=4$ and $n=10^4$ and for $k=5$ and $n=3\,000$.
In~$\R^3$, a recursive call takes about $1.5$ to $2$ times as long as in the plane.
For $k=2,3,4,5$, the running time grows as about $n^{1.32}$, $n^{1.22}$, $n^{1.01}$, and $n^{1.00}$, and the medians for the same values of~$n$ are below $21$\,s, $1.5$\,s, $0.7$\,s, and $0.12$\,s.

\subparagraph*{Other related work.}
Before~\cite{AbrahamsenBMNT24}, the fastest exact algorithm for \MSR{2} in the plane, there called the 2-median problem, took $O(n^2\log^2 n\log^2\log n)$ expected time~\cite{Eppstein92}.
For any monotone function of the cluster radii or of the cluster diameters (the largest distance between two points of a cluster), some optimal planar clustering has every two clusters separated by a line, and these problems take $O(n^{6k})$ time for fixed~$k$~\cite{CapoyleasRW91}.
For the maximum diameter in the plane, three clusters take $O(n^2\log^2 n)$ time, and four, five, and six clusters take $O(n^8\log^2 n)$, $O(n^{12}\log^2 n)$, and $O(n^{14}\log^2 n)$ time~\cite{HagauerR97}.
For the sum of diameters, two clusters in the plane take near-linear time~\cite{Hershberger92}, and an $n^{O(k^2)}$-time algorithm in general metrics~\cite{BehsazS15} is improved to $n^{O(k)}$ in~\cite{BanerjeeBGH25}.
With centers at input points, the planar problem is polynomial even for $k$ part of the input~\cite{GibsonKKPV12}, in estimated time $O(n^{881})$~\cite{AbrahamsenBMNT24}.

Approximation algorithms are of a different nature.
In general metrics, constant-factor approximations are known~\cite{CharikarP04,BuchemERW24}; in metrics of doubling dimension~$d$, a $(1+\eps)$-approximation takes $O(kn)+(1/\eps)^{O(dk)}$ time~\cite{BanerjeeBGH25}; see also~\cite{BanerjeeBGH24}.

The objective $\sum\rho_j^\alpha$, where $\alpha=2$ gives the total area and $\alpha\ge 2$ models transmission energy, is studied in~\cite{BiloCKK05,AltABEFKLMW06}.
In the plane, it is NP-hard for every $\alpha>1$ with centers from a given set~\cite{AltABEFKLMW06}, and for every $\alpha\ge 2$ with centers at input points and $k$ part of the input~\cite{BiloCKK05}, unlike for $\alpha=1$~\cite{GibsonKKPV12}; for $\alpha=2$, an $11.078$-approximation in general metrics is known~\cite{FriggstadJ26}.
For $k=2$ in the plane, any monotone function of the two radii, and so $\alpha=2$, can be optimized in $O(n^2\log^2 n\log^2\log n)$ expected time~\cite{Eppstein92}; with~\cite{CapoyleasRW91}, this gives, by our own accounting, $O(n^{3k-4}\log^2 n\log^2\log n)$ for fixed $k\ge 3$.
The Split Lemma and our algorithm extend to $0<\alpha\le 1$, since then $\sum\rho_j\le(\sum\rho_j^\alpha)^{1/\alpha}$.

As $\alpha\to\infty$, we get the $k$-center problem that minimizes the maximum radius and is NP-hard in the plane~\cite{MegiddoS84}.
Known algorithms take $n^{O(\sqrt k)}$ time in the plane~\cite{HwangLC93}, $n^{O(k^{1-1/d})}$ time in~$\R^d$~\cite{AgarwalP02}, and $O(n\log n)$ time for $k=2$ in the plane~\cite{ChoOWX24}.

The one-dimensional lemma behind our Projection Lemma comes from the proof of the covering theorem of~\cite{GoodmanG45}, discussed in~\cite{AkopyanBG18}; for other convex bodies, see~\cite{Hadwiger47,BezdekL16,AkopyanBG18}.

\subparagraph*{Organization.}
\Cref{sec:prelim} fixes notation.
\Cref{sec:projection} proves the Projection Lemma.
\Cref{sec:split} derives the Split Lemma and the structure of optimal solutions.
\Cref{sec:algorithm} gives the algorithm and proves \cref{thm:main}.
\Cref{sec:experiments} reports experiments with an implementation.

\section{Preliminaries}\label{sec:prelim}

This section fixes notation for clusterings and minimum enclosing balls, defines the directions of our cuts, and proves the one-dimensional lemma behind the Projection Lemma.

For a non-empty finite set $Q\subset\R^d$, $\MEB(Q)$ denotes the minimum enclosing ball of~$Q$, and $\radius(Q)$ its radius.
A \emph{clustering} of $Q$ is a partition $\mathcal C$ of $Q$ into non-empty sets, called \emph{clusters}, and its cost is $\cost(\mathcal C)=\sum_{C\in\mathcal C}\radius(C)$.
A \emph{$j$-clustering} is a clustering with at most $j$ clusters.
We write $\OPT_j(Q)$ for the minimum cost of a $j$-clustering of~$Q$.
Allowing \emph{at most} $j$ clusters makes no difference when $|Q|\ge j$, because splitting a single point off a cluster never increases the cost.
Since every $j'$-clustering is a $j$-clustering for $j\ge j'$, we have $\OPT_j(Q)\le\OPT_{j'}(Q)$.
Also, $\OPT_1(Q)=\radius(Q)$.

\subparagraph*{Support sets and directions.}
Let $|Q|\ge 2$, and let $E=\MEB(Q)$ have center $c$ and radius~$r>0$ (in the introduction, $D=\MEB(P)$).
A \emph{support set} of $Q$ is a set $S\subseteq Q\cap\partial E$ with $|S|\le d+1$ and $c\in\conv(S)$; its points are \emph{support points}.
A support set exists: if $c\notin\conv(Q\cap\partial E)$, moving the center slightly toward this hull would shrink the enclosing ball, and by Carathéodory's theorem $d+1$ points suffice; see also~\cite[Lemma~2.2]{BadoiuHI02} and~\cite{Welzl91}.
Conversely, let $S\subseteq Q\cap\partial E$ with $c\in\conv(S)$, say $c=\sum_{y\in S}\mu_y y$ with $\mu_y\ge0$ and $\sum_y\mu_y=1$.
For $c'\neq c$, $\sum_y\mu_y\ip{y-c}{c'-c}=0$, so some $y\in S$ has $\ip{y-c}{c'-c}\le0$ and $\|y-c'\|^2\ge\|y-c\|^2+\|c'-c\|^2>r^2$; thus $\MEB(S)=E$ as $S\subseteq\partial E$.
So every inclusion-minimal $S\subseteq Q$ with $\MEB(S)=E$ is a support set: it has a support set $S'\subseteq S$, and $\MEB(S')=E$, so $S'=S$ by minimality.

Thus, for fixed $d$, a support set can be computed deterministically in $O(|Q|)$ time: the prune-and-search algorithms of~\cite{Megiddo83} in the plane and~\cite{Dyer86} in~$\R^d$ discard points without changing the minimum enclosing ball until $O(1)$ points remain, and among these an inclusion-minimal subset with the same ball is found in $O(1)$ time.
For $q\in S$, the unit vector $u_q=(q-c)/r$ points from $c$ to~$q$, and $c+\R u_q$ contains the diameter of $E$ through $q$ used in~\cite{AbrahamsenBMNT24}.

\subparagraph*{Projections.}
For a closed ball $X$ with center $x$ and radius $\rho_X$ and a unit vector $u$, let
\[
  \tp_u(X)=\max_{y\in X}\ip{y}{u}=\ip{x}{u}+\rho_X,\qquad
  \pi_u(X)=[\tp_u(X)-2\rho_X,\;\tp_u(X)]\subset\R
\]
be, respectively, the height of the top of $X$ in direction $u$ and the orthogonal projection of $X$ onto the line $\R u$, identified with~$\R$.
Heights are measured from the origin; whenever we use them, the center of the relevant minimum enclosing ball is at the origin.

Consider a family of intervals of prescribed lengths, of total length~$L$, whose union is an interval with right endpoint~$b$.
Give each midpoint weight equal to the length of its interval.
The resulting centroid lies farthest to the left when the intervals are placed end to end.
In this configuration, the centroid is the midpoint of $[b-L,b]$.
The following lemma expresses this observation as an inequality.
It is the right-endpoint bound in the interval lemma of~\cite{GoodmanG45}, restated in~\cite[Lemma~1.2]{AkopyanBG18}.
We give a complete proof.

\begin{lemma}\label{lem:interval}
Let $I_1,\dots,I_m\subset\R$ be closed intervals, possibly of length~$0$, with lengths $\ell_1,\dots,\ell_m$ and midpoints $c_1,\dots,c_m$, whose union is an interval with right endpoint~$b$.
Then
\[
  \sum_i\ell_i\,(b-c_i)\;\le\;\frac12\Bigl(\sum_i\ell_i\Bigr)^2.
\]
\end{lemma}
\begin{proof}
Let the union be $[a,b]$, let $w=b-a$ and $L=\sum_i\ell_i$, and let $\nu(x)$ be the number of intervals that contain $x\in\R$.
Then $\nu(x)\ge1$ for $x\in[a,b]$, and $\int_a^b \nu(x)\,dx=L$.
Since $\ell_i(b-c_i)=\int_{I_i}(b-x)\,dx$, and $0\le b-x\le w$ for $x\in[a,b]$,
\[
  \sum_i\ell_i(b-c_i)=\int_a^b(b-x)\,dx+\int_a^b(b-x)\bigl(\nu(x)-1\bigr)\,dx\le\frac{w^2}2+w(L-w)\le\frac{L^2}2,
\]
where the last step holds as the difference is $(L-w)^2/2$.
\end{proof}

\subparagraph*{Model of computation.}
We use the real RAM.
In particular, we assume that two sums of at most $k$ radii can be compared in constant time.
The algorithms of~\cite{AbrahamsenBMNT24} also compare sums of radii.
As noted in footnote~1 of that paper, it is unknown whether sums of square roots can be compared in polynomial time.

\section{Projection Lemma}\label{sec:projection}

The Projection Lemma, on which the structural results of \cref{sec:split} rest, adapts the covering argument of~\cite{GoodmanG45} to a prescribed set of directions.
The geometric idea is to weight the center of each ball by its radius.
Let $g$ be the resulting weighted center of the balls.
In every direction, a ball of radius $\rho_X$ projects to an interval of length $2\rho_X$.
Thus the centroid of the projected intervals is the projection of~$g$ in every direction.
Whenever the projected union is connected, \cref{lem:interval} places $g$ in a slab of width $\sum_X\rho_X$ immediately below the hyperplane through the top of the family in that direction.
If the top reaches height~$1$ and $\sum_X\rho_X<1$, the entire slab lies at positive height.
The lemma follows because $g$ cannot lie above the origin in all of the prescribed directions, as their convex hull contains the origin.

\begin{lemma}[Projection Lemma]\label{lem:projection}
Let $u_1,\dots,u_t\in\R^d$ be unit vectors whose convex hull contains the origin.
Let $\mathcal F$ be a finite non-empty family of closed balls, possibly of radius~$0$ and with repetitions, and let $\rho_X$ denote the radius of $X\in\mathcal F$.
Suppose that for every $i\in\{1,\dots,t\}$:
\begin{enumerate}[(a)]
\item some $X_i\in\mathcal F$ satisfies $\tp_{u_i}(X_i)\ge 1$, and
\item the union $\bigcup_{X\in\mathcal F}\pi_{u_i}(X)$ is connected, that is, it is an interval.
\end{enumerate}
Then $\sum_{X\in\mathcal F}\rho_X\ge 1$.
\end{lemma}

\begin{figure}[t]
  \centering
  \includegraphics{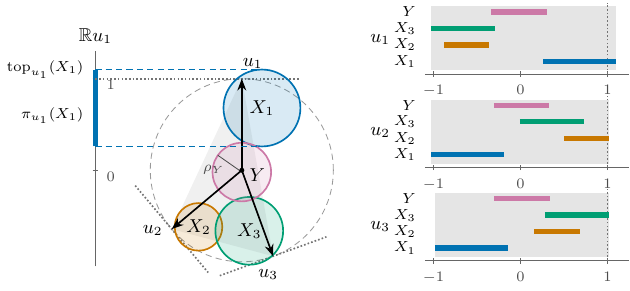}
  \caption{\Cref{lem:projection} in the plane, with $t=3$ and $\mathcal F=\{X_1,X_2,X_3,Y\}$.
  Left: the directions $u_i$, whose convex hull (gray) contains the origin, and the lines of height~$1$ (dotted).
  Right: the projections in each direction; (a) holds as $X_i$ reaches height~$1$, and (b) as their union is an interval.}
  \label{fig:projlemma}
\end{figure}

\Cref{fig:projlemma} illustrates the statement.
In our application, the threshold $1$ in (a) is the radius of the minimum enclosing ball after scaling, the directions are $u_q$ for the support points~$q$, and $X_q$ is the cluster ball containing~$q$.
For $t=2$, we have $u_2=-u_1$, so hypotheses~(a) and~(b) imply that the projections onto their common line cover $[-1,1]$, of length~$2$.
This recovers the $k=2$ argument of~\cite{AbrahamsenBMNT24}.

\begin{proof}
Since $0\in\conv\{u_1,\dots,u_t\}$, every $y\in\R^d$ has $\ip{y}{u_i}\le0$ for some~$i$, as otherwise $\ip{y}{\cdot}$ would be positive on this convex hull.
For $X\in\mathcal F$, let $x_X$ be its center, and let $\sigma=\sum_{X}\rho_X$ and $z=\sum_X\rho_X x_X$.

If $\sigma=0$, every ball of $\mathcal F$ is a point.
By (b), all of them have the same projection onto $\R u_i$, which is at least $1$ by~(a).
So every $X\in\mathcal F$ satisfies $\ip{x_X}{u_i}\ge 1$ for all~$i$, which is false for the $i$ with $\ip{x_X}{u_i}\le0$.
Hence $\sigma>0$.

Choose $i$ with $\ip{z}{u_i}\le0$.
The intervals $\pi_{u_i}(X)$, $X\in\mathcal F$, have lengths $2\rho_X$ and midpoints $\ip{x_X}{u_i}$, and by (b) their union is an interval.
By (a), its right endpoint $b_i$ satisfies $b_i\ge\tp_{u_i}(X_i)\ge 1$.
\Cref{lem:interval} gives $\sum_X 2\rho_X\,(b_i-\ip{x_X}{u_i})\le 2\sigma^2$, that is, $\sigma b_i-\ip{z}{u_i}\le\sigma^2$.
Since $b_i\ge1$ and $\ip{z}{u_i}\le0$, this gives $\sigma\le\sigma^2$, and as $\sigma>0$, we get $\sigma\ge1$.
\end{proof}

\section{Structure of Optimal Solutions}\label{sec:split}

We now apply the Projection Lemma to clusterings.
For two and three clusters, this gives the structural lemmas of~\cite{AbrahamsenBMNT24} (Lemma~9 only in a weaker form), and for general $k$ a hierarchy of cuts that the algorithm of \cref{sec:algorithm} searches.
Intuitively, each support point lies in a cluster ball, so by \cref{lem:projection}, if a clustering costs less than the radius of the minimum enclosing ball, then the projections of its cluster balls leave a gap in some support direction.
A hyperplane orthogonal to that direction through the gap splits the clusters into two non-empty groups.

\begin{lemma}[Split Lemma]\label{lem:split}
Let $Q\subset\R^d$ be finite with $|Q|\ge2$, let $E=\MEB(Q)$ have center $c$ and radius $r$, and let $S$ be a support set of~$Q$.
Let $\mathcal C$ be a clustering of $Q$ with $\cost(\mathcal C)<r$.
Then there exist $q\in S$ and a hyperplane $H$ orthogonal to $u_q$ such that $H\cap Q=\emptyset$, every cluster of $\mathcal C$ lies in one of the two open halfspaces bounded by $H$, and both halfspaces contain a cluster.
\end{lemma}

\begin{proof}
Translate and scale so that $c=0$ and $r=1$.
Let $\mathcal F$ be the family $(\MEB(C))_{C\in\mathcal C}$ of cluster balls, and for $q\in S$ let $X_q$ be the minimum enclosing ball of the cluster containing~$q$.
Since $c\in\conv(S)$, the origin lies in the convex hull of the unit vectors $u_q$, $q\in S$.
Moreover, $\tp_{u_q}(X_q)\ge\ip{q}{u_q}=1$, so hypothesis~(a) of \cref{lem:projection} holds for these directions.
Since $\sum_{X\in\mathcal F}\rho_X=\cost(\mathcal C)<1$, hypothesis~(b) must fail for some $q\in S$.
That is, there is $\eta\in\R$ outside all intervals $\pi_{u_q}(X)$, $X\in\mathcal F$, with intervals on both sides of~$\eta$.
Let $H=\{y:\ip{y}{u_q}=\eta\}$.
Each ball of $\mathcal F$ is disjoint from $H$, so each cluster lies in one open halfspace.
Every point of $Q$ lies in some ball, so $H\cap Q=\emptyset$.
Both halfspaces contain a ball, and hence a cluster.
\end{proof}

\begin{figure}[t]
  \centering
  \includegraphics{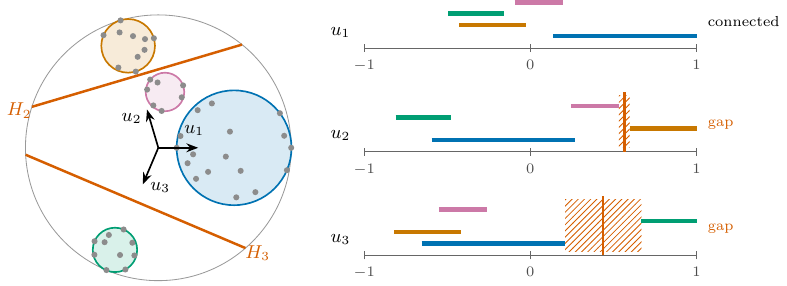}
  \caption{\Cref{lem:split} on the instance of \cref{fig:instance}, where $\cost=0.946<r=1$.
  Right: the projections of the cluster disks $C_1,\dots,C_4$ (bottom to top in each row).
  Along $u_1$ they form an interval; along $u_2$ and $u_3$ they have a gap (hatched), and a line in it (left: $H_2$, $H_3$) splits the clusters.}
  \label{fig:projections}
\end{figure}

\Cref{fig:projections} shows the lemma on the instance of \cref{fig:instance}.

\subparagraph*{Two and three clusters.}
Lemmas~5 and~6 of~\cite{AbrahamsenBMNT24} are the case $j=2$ of the next corollary in the plane and in~$\R^d$, and Lemma~9 strengthens its planar case $j=3$.

\begin{corollary}\label{cor:k3}
Let $Q\subset\R^d$ be finite with $|Q|\ge2$, let $S$ be a support set of~$Q$, and let $j\in\{2,3\}$.
Then some optimal $j$-clustering $\mathcal C$ of $Q$ is either $\{Q\}$, or has a cluster that is separated from the union of the others by a hyperplane orthogonal to $u_q$ for some $q\in S$.
\end{corollary}
\begin{proof}
If $\OPT_j(Q)=\radius(Q)$, then $\{Q\}$ is optimal.
Otherwise, an optimal $j$-clustering costs less than $\radius(Q)$, and \cref{lem:split} gives a hyperplane $H$ with clusters on both sides.
With at most three clusters, one side contains exactly one cluster.
\end{proof}

In~\cite[Lemma~9]{AbrahamsenBMNT24}, the separated cluster is the one containing~$q$.
In \cref{cor:k3}, the cluster containing $q$ lies on the side of $H$ in direction~$u_q$, because $q$ maximizes $\ip{y}{u_q}$ over $y\in Q$; but it may be one of two clusters on that side.
The weaker form suffices for the algorithm, which tries every division of the budget between the two sides of each candidate hyperplane.
In exchange, our proof has no case analysis and holds in~$\R^d$.
It also does not use the fact that some optimal solution has pairwise disjoint cluster balls~\cite[Lemma~2]{AbrahamsenBMNT24}, which holds because two overlapping balls lie in one ball whose radius is at most the sum of theirs (the two-ball case of the covering theorem of~\cite{GoodmanG45}).

\begin{figure}[t]
  \centering
  \includegraphics{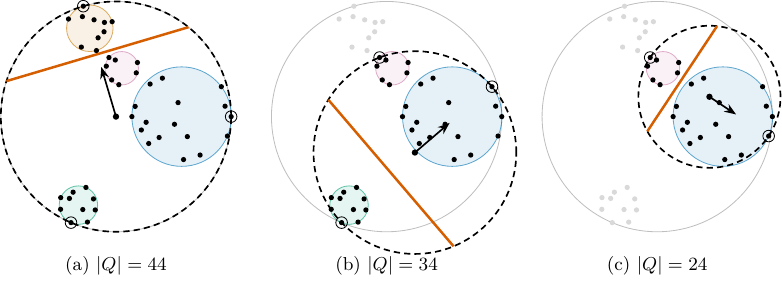}
  \caption{The recursive cuts of \cref{sec:split} and \cref{alg:split} on the instance of \cref{fig:instance}: the current set $Q$ (black), its minimum enclosing disk (dashed), support set (circled), direction (arrow), and cut (solid).
  (a)~The line $H_2$ of \cref{fig:projections}.
  (b),(c)~Later directions come from~$Q$, not from~$D$.}
  \label{fig:recursion}
\end{figure}

\subparagraph*{Hierarchical structure for general $k$.}
Let $\mathcal C$ be an optimal $j$-clustering of~$Q$ with the fewest clusters.
For every union $Q'$ of at least two of its clusters, the radii of these clusters sum to less than $\radius(Q')$, as otherwise replacing them by the single cluster $Q'$ would give an optimal clustering with fewer clusters.
So \cref{lem:split} applies to the clusters in~$Q'$, and splits $Q'$ into two unions of clusters by a hyperplane orthogonal to $u_q$ for some $q$ in a support set of~$Q'$.
Recursing from $Q$, the clusters of $\mathcal C$ arise from a hierarchy of such cuts, each orthogonal to a direction determined by the set being cut (\cref{fig:recursion}).

\section{Algorithms}\label{sec:algorithm}

The hierarchy of cuts in \cref{sec:split} suggests a recursive algorithm.
We do not know the hierarchy, but each cut is orthogonal to one of at most $d+1$ directions determined by the current set, and along each direction there are fewer than $n$ combinatorially distinct cuts.
So the algorithm \Split{} (\cref{alg:split}) tries every such cut, with every division of the budget of clusters between the two sides, and recurses on both sides.
The recursion stops at budget~$2$, where the task is to find the best single cut.
For this base case, we use the sweep of~\cite{AbrahamsenBMNT24}, which maintains the minimum enclosing balls of the two sides with the dynamic data structures of~\cite{Eppstein92,AgarwalM95}.
We prove correctness, then describe the base case and bound the running time.

\begin{algorithm}[t]
\caption{$\Split(Q,j)$: returns $\OPT_j(Q)$ for a non-empty finite $Q\subset\R^d$ and $j\ge 1$.}
\label{alg:split}
\begin{algorithmic}[1]
\If{$j=1$ or $|Q|\le 1$} \Return $\radius(Q)$ \EndIf
\If{$j=2$} \Return $\Sweep(Q)$ \Comment{base case, see below} \EndIf
\State compute $E=\MEB(Q)$ with center $c$ and radius $r$, and a support set $S$ of $Q$\label{ln:start}
\State $\mathit{best}\gets r$
\For{each $q\in S$}
  \State sort $Q$ by $\ip{\cdot}{u_q}$ as $x_1,\dots,x_{n'}$
  \For{each $s\in\{1,\dots,n'-1\}$ with $\ip{x_s}{u_q}<\ip{x_{s+1}}{u_q}$}
    \State $A\gets\{x_1,\dots,x_s\}$; $B\gets\{x_{s+1},\dots,x_{n'}\}$
    \For{$j_1=1,\dots,j-1$}
      \State $\mathit{best}\gets\min\bigl(\mathit{best},\ \Split(A,j_1)+\Split(B,j-j_1)\bigr)$
    \EndFor
  \EndFor
\EndFor
\State \Return $\mathit{best}$\label{ln:end}
\end{algorithmic}
\end{algorithm}

The subroutine $\Sweep(Q)$ returns the value that lines~\ref{ln:start}--\ref{ln:end} of \cref{alg:split} would return for $j=2$.
For $j=2$, we have $j_1=1$ and $\Split(\cdot,1)=\radius(\cdot)$, so this value is the minimum of $\radius(Q)$ and of $\radius(A)+\radius(B)$ over all splits of $Q$ into a prefix $A$ and a suffix $B$ in the sorted order along some $u_q$, $q\in S$.

\begin{lemma}\label{lem:correct}
$\Split(Q,j)=\OPT_j(Q)$ for every non-empty finite $Q\subset\R^d$ and every $j\ge 1$.
\end{lemma}
\begin{proof}
By induction on $|Q|$.
The case $j=1$ or $|Q|\le1$ is clear, so let $j\ge 2$ and $|Q|\ge 2$.
By the definition of \Sweep, we may assume that lines~\ref{ln:start}--\ref{ln:end} are executed, also for $j=2$.

First, every candidate value is the cost of a $j$-clustering of~$Q$, so $\Split(Q,j)\ge\OPT_j(Q)$.
This is clear for $r=\cost(\{Q\})$, and by induction, $\Split(A,j_1)$ and $\Split(B,j-j_1)$ are the costs of a $j_1$-clustering of $A$ and a $(j-j_1)$-clustering of~$B$, whose union is a $j$-clustering of~$Q$.

We now show that $\Split(Q,j)\le\OPT_j(Q)$.
Let $\mathcal C$ be an optimal $j$-clustering.
Since $\{Q\}$ is a $j$-clustering, $\cost(\mathcal C)\le\radius(Q)$.
If equality holds, we are done, since $\mathit{best}\le r$.
Otherwise, $\cost(\mathcal C)<\radius(Q)$, and \cref{lem:split} gives $q\in S$ and a hyperplane $H$ orthogonal to $u_q$, avoiding~$Q$, with clusters on both sides.
It splits $Q$ into a prefix $A$ and a suffix $B$ of the sorted order along~$u_q$.
These sets are non-empty unions of $m_A\ge 1$ and $m_B\ge 1$ clusters of $\mathcal C$, respectively, with $m_A+m_B\le j$.
The algorithm considers this split with $j_1=m_A$.
Since $j-m_A\ge m_B$ and $\OPT$ is non-increasing in the budget,
\begin{align*}
  \OPT_j(Q)=\cost(\mathcal C)&\;\ge\;\OPT_{m_A}(A)+\OPT_{m_B}(B)\\
  &\;\ge\;\OPT_{m_A}(A)+\OPT_{j-m_A}(B).
\end{align*}
By induction, as $|A|,|B|<|Q|$, the right-hand side equals $\Split(A,m_A)+\Split(B,j-m_A)$, which is one of the candidates.
\end{proof}

To report an optimal clustering and not only its cost, each call also returns a split and a division of the budget that attain its minimum, or reports that $\{Q\}$ does.
Starting from the root, we call \Split{} again on the two sides of the returned split with their budgets, and recurse.
These are fewer than $2k$ further calls on at most $n$ points with budget at most~$k$, so the time bound does not change.

\subparagraph*{The base case.}
\Sweep{} sweeps a hyperplane through the sorted order along each of the at most $d+1$ directions, as in~\cite[Algorithm~1]{AbrahamsenBMNT24}.
It needs the radii of all prefixes $A$ and suffixes~$B$.
The suffixes are the prefixes of the reversed order, so it suffices to insert the points into a dynamic data structure for the minimum enclosing ball, once in sorted and once in reversed order.
Let $T_2(n)$ be the running time of \Sweep{} on $n$ points.
In the plane, as in~\cite[Theorem~4]{AbrahamsenBMNT24}, we use the structure for \emph{semi-online} dynamic linear programming with a fixed objective function~\cite{Eppstein92}.
Semi-online means that the deletion time of each element is known when it is inserted; here, no element is deleted.
It maintains the minimum enclosing disk in amortized expected $O(\log^2 n\log^2\log n)$ time per update; a deterministic worst-case bound of $O(\log^4 n)$ is also stated there, and the deterministic bounds of~\cite{AbrahamsenBMNT24} rely on it.
In $\R^d$, $d\ge 3$, as in~\cite[Theorem~7]{AbrahamsenBMNT24}, the minimum enclosing ball can be maintained in amortized time $O(n^{1-1/(\lceil d/2\rceil+1)+\eps})$ per update, for every $\eps>0$, as stated in~\cite[Section~1]{AgarwalM95} with a reference to~\cite{Megiddo83}.
Hence $T_2(n)$ is $O(n\log^2 n\log^2\log n)$ in expectation or $O(n\log^4 n)$ deterministically in the plane, and $O(n^{2-\delta})$ for every $\delta<1/(\lceil d/2\rceil+1)$ in~$\R^d$.
Without dynamic structures, computing the $O(n)$ prefix and suffix radii from scratch~\cite{Megiddo83,Dyer86} gives $T_2(n)=O(n^2)$ deterministically.

\subparagraph*{Running time.}
We bound the running time by induction on the budget.

\begin{lemma}\label{lem:time}
For $j\ge1$, let $T_j(n)$ be the maximum running time of $\Split(Q,j)$ over sets $Q$ of at most $n$ points; in particular, $T_2(n)$ is the running time of the base case \Sweep.
Suppose that $T_2(n)\ge n$.
Then $T_j(n)=O(n^{j-2}\,T_2(n))$ for every fixed $j\ge 2$ and~$d$.
\end{lemma}
\begin{proof}
Computing $\radius(Q)$ takes $O(n)$ time~\cite{Megiddo83,Dyer86}, so $T_1(n)=O(T_2(n))$.
Let $j\ge3$.
Besides the recursive calls, a call computes $E$ and $S$, sorts $Q$ along at most $d+1$ directions, and forms $A$ and $B$ for fewer than $(d+1)n$ splits, in $O(n^2)\subseteq O(n\,T_2(n))$ time.
For each split, it makes the calls $\Split(A,j_1)$ and $\Split(B,j-j_1)$ for $j_1\in\{1,\dots,j-1\}$, on at most $n$ points each.
Hence $T_j(n)=O(n\,T_2(n))+2(d+1)\,n\sum_{i=1}^{j-1}T_i(n)$, and by induction on~$j$ each term is $O(n^{j-2}\,T_2(n))$.
\end{proof}

\begin{proof}[Proof of \cref{thm:main}]
By \cref{lem:correct}, $\Split(P,k)$ returns $\OPT_k(P)$, and we have seen how to report an optimal clustering.
By \cref{lem:time}, its running time is $O(n^{k-2}\,T_2(n))$.
In the plane, we compute support sets deterministically (\cref{sec:prelim}), so the set of calls to \Sweep{} does not depend on random choices.
Hence the expected total time is the sum of their expected times, and $T_2(n)=O(n\log^2 n\log^2\log n)$ in expectation gives $O(n^{k-1}\log^2 n\log^2\log n)$ expected time.
With the deterministic base case, $T_2(n)=O(n\log^4 n)$ gives $O(n^{k-1}\log^4 n)$ time.
In $\R^d$, $T_2(n)=O(n^{2-\delta})$ for every $\delta<1/(\lceil d/2\rceil+1)$ gives $O(n^{k-\delta})$.
\end{proof}

Both planar bounds come from variants of the same structure~\cite{Eppstein92} and affect only the base case.
Without dynamic structures, the algorithm is elementary and runs in $O(n^k)$ deterministic time for every fixed~$d$, which still beats enumeration.

\subparagraph*{Axis-parallel squares.}
In the rectilinear variant, we cover $P\subset\R^2$ by $k$ axis-parallel squares and minimize the sum of their side lengths.
Here the role of the minimum enclosing ball is played by the bounding box, and the projection argument becomes one-dimensional.
For $k=3$, this is the remark in~\cite{AbrahamsenBMNT24} that a vertical or horizontal line separates one square from the other two.

\begin{remark}\label{rem:squares}
For every fixed $k\ge2$, the rectilinear variant of \MSR{k} on $n$ points in the plane can be solved in $O(n\log n+n^{k-1})$ time.
\end{remark}
\begin{proof}
For a set $Q$, assume without loss of generality that the width $w$ of its bounding box is at least its height.
A single square of side $w$ covers $Q$, and no smaller square does.
Take an optimal clustering of $Q$ with budget~$j$, and assume that the sum of the side lengths of its clusters is less than~$w$, as otherwise the single square is optimal.
The $x$-extent of each cluster is at most its side length, so the $x$-extents cannot cover the full $x$-range of $Q$, which has length $w$, and they leave a gap.
A vertical line in the gap splits the clusters into two non-empty groups.
Hence the recursion of \cref{alg:split}, with the single direction of the longer side of the current bounding box, is correct by the proof of \cref{lem:correct}.

For the running time, sort $P$ by $x$ and by $y$ once, in $O(n\log n)$ time.
Splitting both sorted lists into the two sides of a split takes linear time.
With presorted input, the best single cut is found in $O(n)$ time from the prefix and suffix bounding boxes, so $T_2(n)=O(n)$.
The proof of \cref{lem:time} then gives $T_j(n)=O(n^{j-1})$ for $j\ge2$.
\end{proof}

For $k=3$, this is $O(n^2)$, which slightly improves the $O(n^2\log n)$ bound mentioned in~\cite{AbrahamsenBMNT24}.

\section{Practical Implementation}\label{sec:experiments}

To show that exact \MSR{k} is practical for small fixed~$k$, we implemented the elementary version of \cref{alg:split} in C++, in~$\R^2$ and~$\R^3$.
The source code, the instance generators, and the measured data are available at \url{https://github.com/gfonsecabr/min-sum-radius}.
We first describe the planar implementation, its pruning rules, the instances, and the measurements, and then the implementation in~$\R^3$.
The input has integer coordinates, and repeated points are removed.
Every geometric predicate is exact: orientations, containment in a disk, and the order along a direction, with its ties.
In the plane, the predicates and the minimum enclosing disks come from the geometry library Pangolin~\cite{pgl}.
The radii, their sums, and the lower bounds and thresholds derived from them are floating-point numbers, so the output is optimal only up to rounding errors in these values; the interval bound below is lowered by a safety margin.

\subparagraph*{Implementation.}
The base case sweeps each support direction once from each side.
The sweep maintains the convex hull of the points seen so far.
When the next point lies outside the current minimum enclosing disk, it recomputes the disk from the hull vertices, in random order, with the algorithm of~\cite{Welzl91}, keeping the new point on the boundary.
This takes $O(n^2)$ expected time per direction in the worst case, which can occur for points in convex position, and close to linear time on typical inputs.
A call computes $\OPT_1(Q),\dots,\OPT_j(Q)$ together, and the values are memoized by a $128$-bit Zobrist hash of the subset~$Q$.
Collisions are not checked; with fewer than $10^{9}$ memoized subsets, their probability is below $10^{-20}$.
With cutoffs (see below), a memoized entry stores a lower and an upper bound for each budget, and is reused only when these suffice for the new threshold.

\subparagraph*{Pruning.}
Most of the running time is saved by branch and bound, which keeps the output optimal.
A recursive call for a split $(A,B)$ and a division $j_1+j_2$ of the budget can improve the solution only if $\OPT_{j_1}(A)+\OPT_{j_2}(B)$ is smaller than the best value found so far for budget $j_1+j_2$.
Branch and bound skips the call when a lower bound on this sum is at least that value.
We use four pruning rules.
\begin{itemize}
\item \emph{Nested parts.} $\OPT_j$ is monotone under inclusion, and the prefixes along a direction are nested.
  So the value computed for a prefix bounds the values of all longer prefixes, and similarly for suffixes.
\item \emph{Intervals.} The one-dimensional argument behind the Projection Lemma gives a lower bound without recursion.
  Let $X$ be covered by $a$ balls with radii $\rho_1,\dots,\rho_a$, each containing a point of~$X$, and let $u$ be a unit vector.
  The projections of the balls onto $\R u$ are intervals of total length $2\sum_i\rho_i$, and their union has at most $a-1$ gaps, each inside a different gap between consecutive points of $\pi_u(X)$.
  Hence $\OPT_a(X)\ge(w-g)/2$, where $w=\max\pi_u(X)-\min\pi_u(X)$ and $g$ is the total length of the $a-1$ largest gaps between consecutive points of $\pi_u(X)$, or of all of them if there are fewer.
  A call evaluates this \emph{interval bound} for every prefix and suffix along each support direction, projected onto each support direction.
  When a split cuts through a cluster, the projections of the two pieces onto another support direction usually overlap, so the bound counts the overlap twice and often exceeds the best value found so far.
  To evaluate the bound, a call deletes the points from a linked list in reverse order and keeps the $a-1$ largest gaps; when one of them disappears and the merged gap does not replace it, it scans the list again.
  This takes $O(n^2)$ time per pair of directions in the worst case.
  In practice it is close to linear: on the instances with $k=5$ and $n=3\,000$, with \texttt{cutoffs}, the rescans examined a median of $2.5$ and at most $5$ gaps per deletion.
  An ordered set of all gaps takes $O(n\log n)$ time, but on the same instances it made the whole solver slower by a median factor of $1.4$ on segments and $2.4$ on the other families.
\item \emph{Cutoffs.} Each call receives, for each budget, the threshold below which its caller needs the value.
  The call returns the exact value only if this value is below the threshold, and otherwise only proves that it is not.
  In the base case, a side of radius below the threshold~$\tau$ has width below~$2\tau$, so only the points within distance $2\tau$ of the two ends of the sorted order are sorted and swept.
\item \emph{Wide gaps.} The recursion tries only cuts at wide gaps between consecutive points; we justify and specify this rule below.
\end{itemize}
In addition, we \emph{reuse $2$-clusterings}: if an optimal $2$-clustering of a prefix is known (not just a bound from a cutoff) and also covers the next points of the sweep, the longer prefixes have the same $\OPT_2$, and no call is needed.
Each pruning level adds rules to the previous one: the level \texttt{none} uses no pruning, \texttt{nested} uses nested parts, \texttt{bounds} adds intervals and the reuse of $2$-clusterings, \texttt{cutoffs} adds cutoffs, and \texttt{gaps}, the default, adds wide gaps.

The rule of wide gaps rests on the following quantitative version of \cref{lem:split}.
Intuitively, closing the gaps between the projections along a suitable support direction and applying \cref{lem:interval} shows that the at most $j-1$ gaps add up to at least the radius of the minimum enclosing ball minus the cost.

\begin{lemma}\label{lem:gaps}
Let $Q\subset\R^d$ be finite with $|Q|\ge2$, let $\MEB(Q)$ have center $c$ and radius~$r$, and let $S$ be a support set of~$Q$.
Let $\mathcal C$ be a clustering of $Q$ with at most $j\ge2$ clusters and $0<\cost(\mathcal C)<r$.
Then there are $q\in S$ and points $x,y\in Q$, consecutive in the order along $u_q$, with $\ip{y-x}{u_q}\ge(r-\cost(\mathcal C))/(j-1)$, such that some hyperplane orthogonal to $u_q$ between $x$ and $y$ has every cluster of $\mathcal C$ in one of its open halfspaces, and clusters in both.
\end{lemma}
\begin{proof}
Translate so that $c=0$.
Let $\mathcal F$ be the family of cluster balls, where $X\in\mathcal F$ has center $x_X$ and radius~$\rho_X$, let $\sigma=\cost(\mathcal C)=\sum_X\rho_X$, and let $o=\sum_X\rho_Xx_X/\sigma$.
As $0\in\conv(S)$, some $q\in S$ has $\ip{o}{u_q}\le0$; let $u=u_q$.
Let $K_1,\dots,K_m$ be the connected components of $\bigcup_X\pi_u(X)$, from top to bottom, and let $g_i$ be the length of the gap between $K_i$ and $K_{i+1}$, and $G=\sum_ig_i$.
Shifting each interval $\pi_u(X)\subseteq K_i$ up by $s_X=g_1+\dots+g_{i-1}\le G$ closes the gaps: the shifted intervals form an interval whose top is the top $b$ of~$K_1$, and $b\ge\tp_u(X)\ge\ip{q}{u}=r$ for the ball $X$ of the cluster of~$q$.
\Cref{lem:interval} for the shifted intervals gives $\sum_X2\rho_X(b-\ip{x_X}{u}-s_X)\le2\sigma^2$, so $\sigma b\le\sigma\ip{o}{u}+\sigma G+\sigma^2$ and $r\le b\le G+\sigma$.
Hence $G\ge r-\sigma>0$, so $m\ge2$, and as $m\le j$, some gap has length $g_i\ge(r-\sigma)/(j-1)$.
No point of $Q$ projects into this gap, as every point lies in a ball, but points of the clusters in $K_i$ and $K_{i+1}$ project above and below it.
So the last point $x$ below the gap and the first point $y$ above it are consecutive along $u$, with $\ip{y-x}{u}\ge g_i$, and a hyperplane orthogonal to~$u$ through the gap avoids every ball and has clusters on both sides.
\end{proof}

Consider a call that needs $\OPT_j(Q)$ only if it is below a threshold~$\tau$, where $\tau$ is lowered to the best value found so far whenever that value is smaller.
For budget~$j$, the call tries only the cuts between consecutive points at distance greater than $(r-\tau)/(j-1)$ along a support direction.
This suffices: if $\OPT_j(Q)<\tau$, then \cref{lem:gaps} gives one of these cuts that splits an optimal $j$-clustering, which is all that the proof of \cref{lem:correct} uses from \cref{lem:split}; a clustering of cost~$0$ has one point per cluster and needs no cut.
Precisely, in a call for $Q$ with budget $j\ge3$, a cut is tried for budget $j'\ge3$ only if the gap between the two consecutive points that it separates is longer than $(\radius(Q)-\tau_{j'})/(j'-1)$, where $\tau_{j'}$ is the smaller of the threshold for budget~$j'$ and the best value found so far for it.
The gaps are known from the sorted orders, so the rule costs constant time per cut; their lengths are floating-point numbers and are enlarged by a safety margin.
The rule is used neither for cuts with budget~$2$ nor in the base case: such cuts need no recursive calls, and the base case computes the radii of all prefixes anyway.

\begin{figure}[t]
  \centering
  \includegraphics{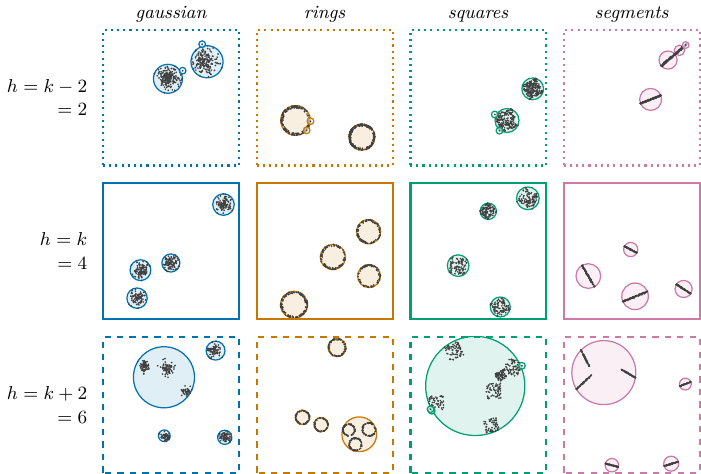}
  \caption{One planar instance of each family (columns) for $h=k-2,k,k+2$ (rows), with $n=400$, $k=4$, and an optimal $4$-clustering; tiny balls are marked by a ring.
  As in \cref{fig:runtime}, frame colors give the family, and frame styles give~$h$: dotted for $h=k-2$, solid for $h=k$, dashed for $h=k+2$.}
  \label{fig:families}
\end{figure}

\subparagraph*{Setup.}
We generated four families of $n$ points in the unit square, each with $h$ planted clusters of equal expected size, and rounded the coordinates to multiples of $10^{-6}$.
Each cluster has a random center and an extent~$R$, uniform in $[\ell,1]\cdot 0.2/\sqrt{h}$, and all its points lie within distance $R$ of its center before rounding: points farther away are rejected and drawn again.
Any two clusters $i$ and $j$ have centers at distance at least $0.75\,(R_i+R_j)$, so their extents may overlap, and the disk of radius $R$ around each center lies in the unit square.
The centers are drawn at random until they satisfy these conditions; after many failed attempts, all extents are shrunk by $10\%$.
\begin{itemize}
\item \emph{gaussian}: Gaussian clusters with standard deviation $R/3$ in each coordinate, and $\ell=0.7$.
\item \emph{rings}: uniform points in annuli with radii $0.85R$ and $R$, and $\ell=0.5$.
\item \emph{squares}: uniform points in randomly rotated squares with half-diagonal $R$, and $\ell=0.5$.
\item \emph{segments}: uniform points on randomly oriented segments of half-length $R$, with Gaussian noise of standard deviation $R/40$ across them, truncated at $3$ standard deviations, and $\ell=0.5$.
\end{itemize}
\Cref{fig:families} shows examples with optimal $4$-clusterings.
In these examples, the optimal clusters are the planted ones for $h=4$; for other values of $h$, the optimum covers several clusters with one ball, or spends balls on single points.
We ran $k=2,3,4,5$, each with $h=k-2$, $k$, and $k+2$ planted clusters (only $h\ge1$), for $17$ values of $n$ spaced geometrically over a factor of $100$, and report the median over five instances of each kind.
The machine has an AMD Ryzen 9 9900X processor and runs Linux; the code was compiled with GCC 16.2.
The single-thread runs were executed one at a time.
We measured \texttt{gaps} on 2026-11-11 and the other levels in October 2026; for $k=2$, where \texttt{gaps} and \texttt{cutoffs} run the same code, their medians at the largest $n$ differ by at most $3\%$.
We count as recursive calls the root and every call that is neither skipped by pruning nor answered from the memo, including the calls that recover an optimal clustering once its cost is known.

\begin{figure}[t]
  \centering
  \includegraphics{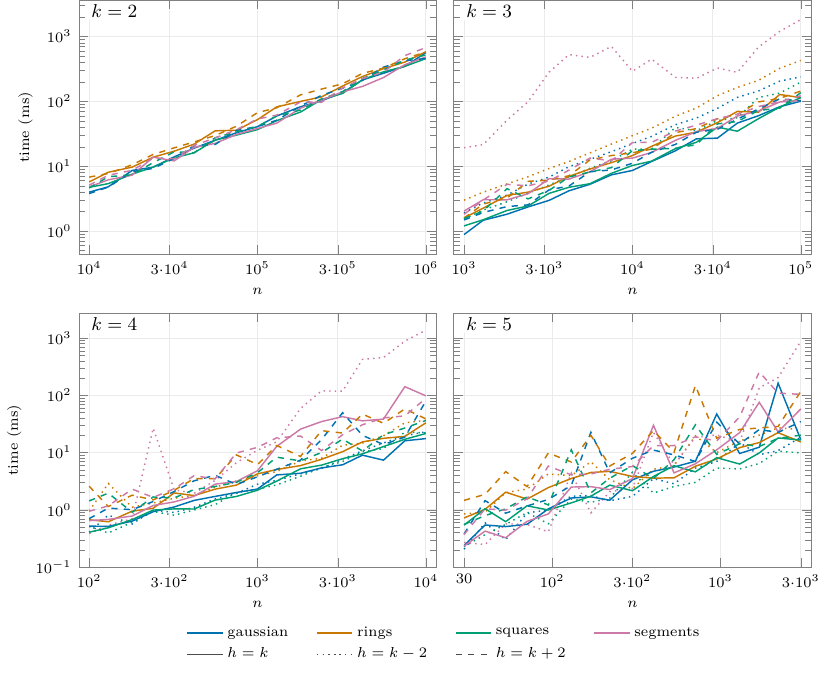}
  \caption{Running time in~$\R^2$ against $n$ on logarithmic scales, median over five instances, with $h=k-2$, $k$, and $k+2$ planted clusters.}
  \label{fig:runtime}
\end{figure}

\begin{table}[t]
\centering
\caption{Running time in milliseconds of the planar implementation for $h=k-2$, $k$, and $k+2$ planted clusters, median over five instances.}
\label{tab:runtime}
\small
\setlength{\tabcolsep}{3.5pt}
\begin{tabular}{rr@{\hspace{1.2em}}rrr@{\hspace{1.2em}}rrr@{\hspace{1.2em}}rrr@{\hspace{1.2em}}rrr}
\toprule
$k$ & $n$ & \multicolumn{3}{c}{gaussian} & \multicolumn{3}{c}{rings} & \multicolumn{3}{c}{squares} & \multicolumn{3}{c}{segments} \\
\cmidrule(l{1em}r){3-5} \cmidrule(l{1em}r){6-8} \cmidrule(l{1em}r){9-11} \cmidrule(l{1em}r){12-14}
 & $h=$ & $k{-}2$ & $k$ & $k{+}2$ & $k{-}2$ & $k$ & $k{+}2$ & $k{-}2$ & $k$ & $k{+}2$ & $k{-}2$ & $k$ & $k{+}2$ \\
\midrule
2 & $10^4$ & -- & 4.0 & 3.8 & -- & 5.7 & 6.8 & -- & 4.7 & 4.6 & -- & 4.8 & 5.1 \\
 & $10^5$ & -- & 41 & 41 & -- & 52 & 67 & -- & 37 & 41 & -- & 38 & 53 \\
 & $10^6$ & -- & 565 & 459 & -- & 583 & 576 & -- & 457 & 520 & -- & 484 & 675 \\
\addlinespace
3 & $10^3$ & 1.9 & 0.9 & 1.5 & 3.0 & 1.6 & 1.6 & 1.5 & 1.2 & 1.6 & 19 & 2.0 & 1.8 \\
 & $10^4$ & 22 & 8.6 & 11 & 30 & 15 & 16 & 18 & 10 & 17 & 291 & 13 & 23 \\
 & $10^5$ & 239 & 101 & 102 & 428 & 114 & 144 & 198 & 114 & 136 & 1\,818 & 104 & 122 \\
\addlinespace
4 & $10^2$ & 0.4 & 0.5 & 0.7 & 1.0 & 0.7 & 2.6 & 0.5 & 0.4 & 1.4 & 0.4 & 0.6 & 0.9 \\
 & $10^3$ & 2.8 & 2.3 & 3.8 & 3.9 & 4.3 & 6.2 & 2.3 & 2.2 & 4.5 & 11 & 4.8 & 12 \\
 & $10^4$ & 23 & 18 & 80 & 37 & 33 & 39 & 22 & 22 & 36 & 1\,373 & 98 & 89 \\
\addlinespace
5 & 30 & 0.2 & 0.2 & 0.4 & 0.9 & 0.7 & 1.5 & 0.2 & 0.5 & 0.6 & 0.3 & 0.2 & 0.4 \\
 & 300 & 1.7 & 3.3 & 8.0 & 2.3 & 3.8 & 9.7 & 4.5 & 2.2 & 5.9 & 2.3 & 3.5 & 5.7 \\
 & 3\,000 & 18 & 17 & 35 & 25 & 15 & 117 & 9.9 & 17 & 20 & 880 & 58 & 104 \\
\bottomrule
\end{tabular}

\end{table}

\begin{figure}[t]
  \centering
  \includegraphics{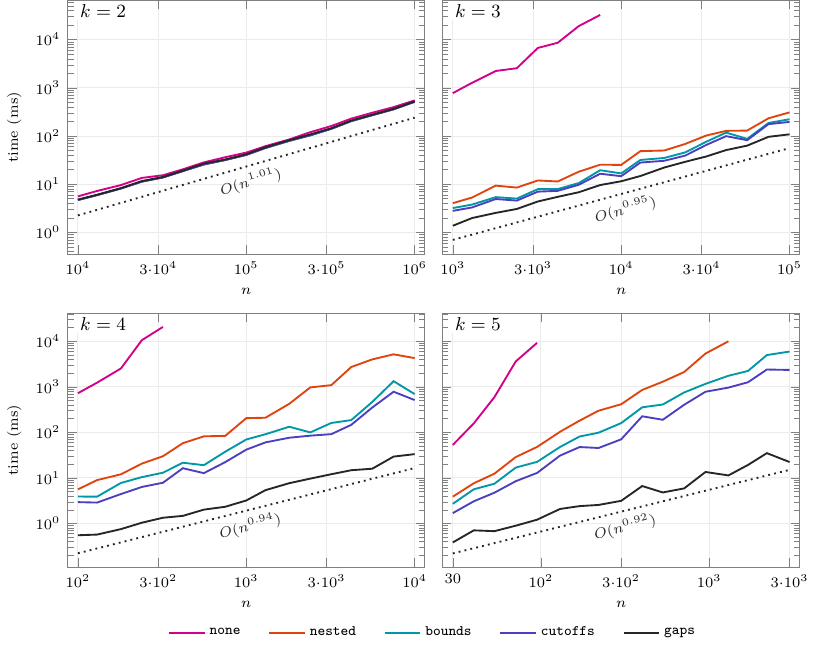}
  \caption{Running time in~$\R^2$ against $n$ for each pruning level with $h=k$: geometric mean over the four families of the median over five instances.
  Dotted: translated least-squares fit to \texttt{gaps}.}
  \label{fig:pruning}
\end{figure}

\subparagraph*{Results.}
\Cref{fig:runtime,tab:runtime} show the median running time with \texttt{gaps}.
With $h=k$, the median time for the largest $n$ is between $457$ and $583$~ms for $k=2$ and $n=10^6$, between $101$ and $114$~ms for $k=3$ and $n=10^5$, between $18$ and $98$~ms for $k=4$ and $n=10^4$, and between $15$ and $58$~ms for $k=5$ and $n=3\,000$.
Least-squares fits on logarithmic scales give growth rates of about $n^{1.01}$, $n^{0.95}$, $n^{0.94}$, and $n^{0.92}$ for $k=2,3,4,5$ (\cref{fig:pruning}).
For $k=2$, the elementary base case thus already grows as about $n^{1.01}$, so the dynamic structures of~\cite{Eppstein92}, which \cref{thm:main} requires, are not needed for nearly linear time on our inputs.
Multiplying $n$ by $10$ multiplies the median time by $9$ to $14$ for $k=2$, by $5$ to $15$ for $k=3$, by $6$ to $21$ for $k=4$ except on \emph{segments} with $h=k-2$ ($125$), and by $2$ to $12$ for $k=5$ except on \emph{segments} ($17$ to $376$).
This is far less than the factor $10^k$ of the bound $O(n^k)$ of the elementary algorithm.

The number $h$ of planted clusters matters.
With $h=k+2$, the optimum has to merge clusters.
For $k\ge4$ and the largest $n$, this makes the median time between $1.2$ and $7.6$ times larger than with $h=k$, except on \emph{segments} with $k=4$, where it is about the same.
With $h=k-2$, the optimum has spare balls, which it spends on single points or on pieces of clusters.
For $k\ge4$ and the largest $n$, the median time is within a factor of $1.7$ of that for $h=k$ on \emph{gaussian}, \emph{rings}, and \emph{squares}, but $14$ to $15$ times larger on \emph{segments}.
There, many ways of cutting the segments into pieces cost almost the same, so the lower bounds prune little, and the optimum of a single segment with a spare ball is close to its radius, so the gaps need not be wide.

Although the growth in~$n$ is far below the worst-case bound, the running time grows with~$k$.
For example, with $n=100$ and $h=k$, the median running time grows from below $0.11$\,ms for $k=2$ to between $0.9$ and $2.0$\,ms for $k=5$; for $k=4$ and $k=5$, it is $6.6$ and $14$ times that for $k=2$ (geometric means over the families).
The running time behaves like the number of recursive calls times~$n$.
The number of calls grows with $k$ but not with $n$, except on \emph{segments} for $k\ge4$.
On the other three families, the geometric mean of the median number of calls is, over all~$n$, at most three for $k=2$, between $5$ and $6$ for $k=3$, between $9$ and $15$ for $k=4$, and between $28$ and $104$ for $k=5$.
A call costs between $120$ and $340$\,ns per point for every $k$ and~$n$ (geometric mean over the four families).
So the running time with $h=k$ is roughly $5\cdot10^{-5}\cdot3^k n$\,ms on our instances: over all~$n$, the median of the geometric mean over the families, divided by~$n/1000$, is $0.46$, $1.2$, $3.9$, and $12.8$\,ms for $k=2,3,4,5$.

\begin{table}[t]
\centering
\caption{Running time in milliseconds and number of recursive calls in~$\R^2$ for each pruning level, median over five instances: \texttt{nested} parts only, \texttt{bounds} adds intervals and reuse of $2$-clusterings, \texttt{cutoffs} adds cutoffs, and \texttt{gaps} adds wide gaps.}
\label{tab:ablation}
\footnotesize
\setlength{\tabcolsep}{2.5pt}
\begin{tabular}{l@{\hspace{0.8em}}rrr@{\hspace{0.8em}}rrr@{\hspace{0.8em}}rrr@{\hspace{0.8em}}rrr}
\toprule
family & \multicolumn{3}{c}{\texttt{nested}} & \multicolumn{3}{c}{\texttt{bounds}} & \multicolumn{3}{c}{\texttt{cutoffs}} & \multicolumn{3}{c}{\texttt{gaps}} \\
\cmidrule(l{0.6em}r){2-4} \cmidrule(l{0.6em}r){5-7} \cmidrule(l{0.6em}r){8-10} \cmidrule(l{0.6em}r){11-13}
\hfill$h={}$ & $k{-}2$ & $k$ & $k{+}2$ & $k{-}2$ & $k$ & $k{+}2$ & $k{-}2$ & $k$ & $k{+}2$ & $k{-}2$ & $k$ & $k{+}2$ \\
\midrule
\multicolumn{13}{l}{\emph{running time (ms)}, $k=3$, $n=10^4$} \\[1pt]
gaussian & 27 & 18 & 24 & 22 & 9.5 & 15 & 23 & 9.5 & 14 & 22 & 8.5 & 11 \\
rings & 32 & 32 & 42 & 28 & 22 & 25 & 29 & 18 & 23 & 29 & 14 & 16 \\
squares & 31 & 21 & 51 & 17 & 13 & 47 & 18 & 12 & 49 & 18 & 10 & 17 \\
segments & 2\,245 & 30 & 94 & 364 & 28 & 90 & 363 & 22 & 67 & 290 & 13 & 23 \\
\addlinespace
\multicolumn{13}{l}{\emph{running time (ms)}, $k=4$, $n=10^3$} \\[1pt]
gaussian & 215 & 127 & 227 & 10 & 35 & 55 & 9.4 & 24 & 29 & 2.8 & 2.3 & 3.8 \\
rings & 233 & 170 & 304 & 16 & 67 & 104 & 11 & 34 & 81 & 3.9 & 4.3 & 6.3 \\
squares & 213 & 163 & 248 & 22 & 32 & 63 & 17 & 16 & 42 & 2.3 & 2.2 & 4.5 \\
segments & 1\,175 & 508 & 290 & 827 & 320 & 196 & 654 & 230 & 148 & 11 & 4.8 & 12 \\
\addlinespace
\multicolumn{13}{l}{\emph{running time (ms)}, $k=5$, $n=300$} \\[1pt]
gaussian & 256 & 277 & 522 & 49 & 103 & 236 & 35 & 32 & 126 & 1.7 & 3.3 & 7.9 \\
rings & 626 & 449 & 930 & 156 & 97 & 224 & 118 & 38 & 138 & 2.3 & 3.8 & 9.7 \\
squares & 469 & 323 & 500 & 100 & 122 & 195 & 81 & 50 & 96 & 4.5 & 2.2 & 5.9 \\
segments & 2\,465 & 731 & 575 & 1\,662 & 532 & 303 & 1\,392 & 408 & 176 & 2.4 & 3.5 & 5.6 \\
\midrule
\multicolumn{13}{l}{\emph{recursive calls}, $k=3$, $n=10^4$} \\[1pt]
gaussian & 17 & 13 & 20 & 8 & 7 & 9 & 8 & 7 & 9 & 7 & 5 & 6 \\
rings & 15 & 13 & 20 & 8 & 9 & 10 & 8 & 9 & 10 & 8 & 5 & 6 \\
squares & 17 & 15 & 31 & 6 & 9 & 21 & 6 & 9 & 21 & 6 & 6 & 9 \\
segments & 1\,244 & 20 & 44 & 305 & 17 & 34 & 305 & 17 & 34 & 252 & 6 & 8 \\
\addlinespace
\multicolumn{13}{l}{\emph{recursive calls}, $k=4$, $n=10^3$} \\[1pt]
gaussian & 1\,891 & 982 & 1\,554 & 91 & 171 & 250 & 92 & 131 & 235 & 14 & 11 & 19 \\
rings & 1\,213 & 741 & 1\,400 & 56 & 184 & 314 & 56 & 173 & 317 & 15 & 17 & 19 \\
squares & 1\,474 & 1\,072 & 1\,389 & 123 & 123 & 302 & 122 & 104 & 285 & 14 & 9 & 19 \\
segments & 5\,559 & 2\,618 & 1\,263 & 3\,898 & 1\,266 & 736 & 3\,957 & 1\,305 & 744 & 59 & 30 & 44 \\
\addlinespace
\multicolumn{13}{l}{\emph{recursive calls}, $k=5$, $n=300$} \\[1pt]
gaussian & 6\,791 & 6\,530 & 12\,119 & 971 & 1\,476 & 3\,131 & 931 & 696 & 2\,031 & 32 & 67 & 103 \\
rings & 9\,366 & 8\,105 & 13\,351 & 1\,590 & 903 & 2\,185 & 1\,416 & 712 & 1\,627 & 28 & 77 & 128 \\
squares & 10\,126 & 7\,353 & 11\,095 & 1\,613 & 1\,813 & 2\,420 & 1\,641 & 1\,001 & 1\,611 & 79 & 44 & 88 \\
segments & 45\,828 & 22\,916 & 9\,679 & 32\,550 & 10\,986 & 4\,439 & 26\,018 & 9\,465 & 3\,526 & 87 & 59 & 77 \\
\bottomrule
\end{tabular}

\end{table}

\Cref{tab:ablation} compares the pruning levels.
Without any of them (\texttt{none}, not in the table), the running time for $k=3$ and $n=10^4$ is between $23$ and $101$~s, that is, between $39$ and $2\,900$ times that of \texttt{nested}.
We ran \texttt{none} with a limit of $2$ minutes per run; for $k\ge4$, it exceeded this limit.
The interval bounds reduce the number of recursive calls by a factor between $1.2$ and $22$, and the running time by a factor between $1.05$ and $21$.
Cutoffs reduce the running time by up to a further factor of $3.3$; for $k=3$, where the times are a few tens of milliseconds, they sometimes increase it by up to $7\%$.
Together, the two reduce the running time by a factor between $1.05$ and $6.2$ for $k=3$.
For $k\ge4$, the factor is between $3.7$ and $23$ on \emph{gaussian}, \emph{rings}, and \emph{squares}, but only between $1.8$ and $3.3$ on \emph{segments}.
Wide gaps reduce the running time by a further factor between $0.98$ and $2.9$ for $k=3$, between $2.9$ and $60$ for $k=4$, and between $9.4$ and $590$ for $k=5$, and they reduce the number of recursive calls by a factor between $1.0$ and $4.2$ for $k=3$, between $3.7$ and $67$ for $k=4$, and between $9.3$ and $300$ for $k=5$.
The largest factors are on \emph{segments}.
There, a cut through a segment is not pruned by the interval bound, as the two pieces barely overlap in the other directions, but it lies in a narrow gap.

\begin{table}[t]
\centering
\caption{Running time in milliseconds in~$\R^2$ for every subset of the four pruning rules and the reuse of $2$-clusterings (\checkmark: used), geometric mean over the $60$ instances of each~$k$ in \cref{tab:ablation}.
In parentheses: the number of these instances that exceeded $2$ minutes.
The top left cell of each block is the default \texttt{gaps}.}
\label{tab:rules}
\small
\setlength{\tabcolsep}{4pt}
\begin{tabular}{cc@{\hspace{1em}}rrrrrrrr}
\toprule
\multicolumn{2}{r}{intervals} & \checkmark & \checkmark & \checkmark & \checkmark & -- & -- & -- & -- \\
\multicolumn{2}{r}{cutoffs} & \checkmark & \checkmark & -- & -- & \checkmark & \checkmark & -- & -- \\
\multicolumn{2}{r}{reuse} & \checkmark & -- & \checkmark & -- & \checkmark & -- & \checkmark & -- \\
\shortstack{nested\\parts} & \shortstack{wide\\gaps} &  &  &  &  &  &  &  &  \\
\midrule
\multicolumn{10}{l}{$k=3$, $n=10^4$} \\[1pt]
\checkmark & \checkmark & 21 & 21 & 21 & 21 & 27 & 27 & 27 & 27 \\
\checkmark & -- & 30 & 30 & 31 & 31 & 46 & 46 & 48 & 48 \\
-- & \checkmark & 23 & 24 & 23 & 24 & 101 & 163 & 63 & 163 \\
-- & -- & 197 & 351 & 117 & 373 & 9\,538 & (3) & 1\,287 & (3) \\
\addlinespace
\multicolumn{10}{l}{$k=4$, $n=10^3$} \\[1pt]
\checkmark & \checkmark & 5.1 & 5.1 & 5.2 & 5.2 & 7.7 & 7.8 & 8.0 & 8.0 \\
\checkmark & -- & 39 & 43 & 54 & 58 & 99 & 165 & 171 & 240 \\
-- & \checkmark & 7.4 & 7.8 & 7.3 & 8.0 & 41 & 68 & 35 & 70 \\
-- & -- & (7) & (11) & (4) & (18) & (42) & (55) & (25) & (56) \\
\addlinespace
\multicolumn{10}{l}{$k=5$, $n=300$} \\[1pt]
\checkmark & \checkmark & 5.5 & 5.5 & 6.2 & 6.2 & 12 & 12 & 13 & 13 \\
\checkmark & -- & 120 & 125 & 198 & 203 & 355 & 404 & 545 & 593 \\
-- & \checkmark & 11 & 12 & 12 & 14 & (2) & (2) & (2) & (2) \\
-- & -- & (26) & (28) & (23) & (30) & (59) & (59) & (50) & (59) \\
\bottomrule
\end{tabular}

\end{table}

\Cref{tab:rules} shows the running time for every subset of the four pruning rules and the reuse of $2$-clusterings, on the instances of \cref{tab:ablation}.
Without any of them, the branch and bound remains, with the radii of the parts with budget~$1$ as the only lower bounds; the level \texttt{none} does not prune at all.
We ran all $32$ subsets with ten runs in parallel and a limit of $2$ minutes per run, and then repeated, one run at a time, the subsets in which every instance finished; on these, the parallel runs were between $4\%$ and $10\%$ slower (10th and 90th percentiles).
No rule is redundant: each one makes the search faster for some subset of the others.
Wide gaps matter most: without them, the default takes $1.45$, $7.7$, and $22$ times as long for $k=3,4,5$, and if nested parts are not used either, then for $k\ge4$ every such subset has instances that exceed the limit.
Nested parts and intervals partly replace each other.
Without nested parts, the default takes $1.10$, $1.46$, and $2.1$ times as long for $k=3,4,5$, and without intervals $1.28$, $1.53$, and $2.2$ times as long; without both, it takes $3.0$ to $7.8$ times as long for $k=3$ and $6.9$ to $14$ times as long for $k=4$, and two instances with $k=5$ exceed the limit.
With wide gaps, cutoffs save at most $16\%$.
Without wide gaps but with nested parts, they save a factor between $1.35$ and $1.72$ for $k=4,5$.
Without nested parts and with reuse of $2$-clusterings, cutoffs can slow the search down, by a factor of up to $7.4$ for $k=3$: a call that receives a cutoff may return only a bound, which the reuse rule cannot use, and which a later request with a higher threshold cannot take from the memo.
Reuse of $2$-clusterings saves at most $13\%$ when at most one of nested parts, intervals, and wide gaps is missing.
When two of them are missing, it saves up to a factor of $3.2$ for $k=3$ and $2.0$ for $k=4$, and for $k=3$ without any of the three, it is what keeps every instance within the limit.

\Cref{fig:pruning} shows the same comparison over the whole range of~$n$.
For $k=2$, the five levels are within $22\%$ of each other, and within $7\%$ at the largest~$n$; \texttt{gaps} runs the same code as \texttt{cutoffs} there.
For larger $k$, the levels separate more as $k$ grows.
At the largest $n$, \texttt{cutoffs} takes $1.8$, $15$, and $105$ times as long as \texttt{gaps} for $k=3,4,5$ (geometric mean over the families), \texttt{bounds} takes $2.1$, $21$, and $266$ times as long, and \texttt{nested} takes $2.9$ and $128$ times as long for $k=3,4$.
Without pruning (\texttt{none}), the running time grows much faster with~$n$, and the median of some family exceeds one minute already for $n=10^4$ with $k=3$, $n=420$ with $k=4$, and $n=130$ with $k=5$.

\subparagraph*{Three dimensions.}
We also implemented the elementary algorithm in~$\R^3$, with the same search and the same pruning.
The input coordinates are integers of absolute value at most $2^{18}$.
Every ball that the algorithm computes is the smallest ball through at most four affinely independent input points, and its center is $p+v/\beta$ for one of these points~$p$, an integer vector~$v$, and a positive integer~$\beta$.
So containment, the support sets, and the order along a direction, with its ties, are again exact; they use $128$-bit integers, except for a few orientation tests in the choice of the support set, which use the multiple-precision integers of Pangolin~\cite{pgl}.
The base case does not maintain a convex hull.
When the next point lies outside the current ball, the sweep recomputes the minimum enclosing ball of the prefix with the algorithm of~\cite{Welzl91}, keeping the new point on the boundary and processing the points that define the previous ball first.
It keeps a reference ball, an earlier minimum enclosing ball shrunk by $25\%$.
As long as the new ball contains the reference ball, the recomputation skips the prefix points inside the reference ball; otherwise, it uses the whole prefix.
The four families are the analogues of the planar ones in the unit cube, with extents uniform in $[\ell,1]\cdot 0.2/h^{1/3}$, the same separation rule, and coordinates rounded to multiples of $5\cdot10^{-6}$:
\emph{gaussian};
\emph{shells}, uniform in spherical shells with radii $0.85R$ and $R$;
\emph{cubes}, uniform in randomly rotated cubes with half-diagonal~$R$;
and \emph{segments}, with Gaussian noise in the two directions orthogonal to the segment.

\begin{figure}[t]
  \centering
  \includegraphics{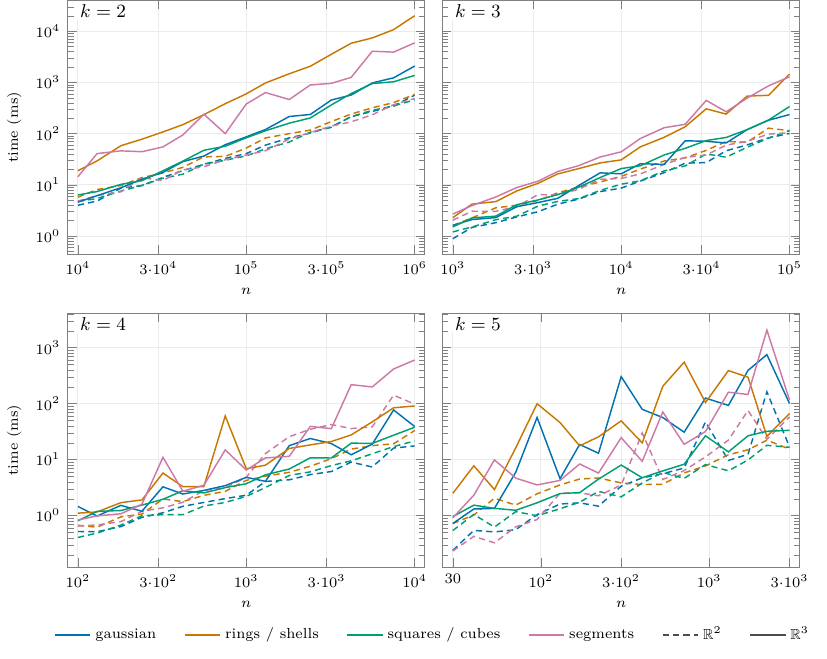}
  \caption{Running time against $n$ with $h=k$ planted clusters, in~$\R^2$ (as in \cref{fig:runtime}) and in~$\R^3$, median over five instances.}
  \label{fig:dims-time}
\end{figure}

\begin{figure}[t]
  \centering
  \includegraphics{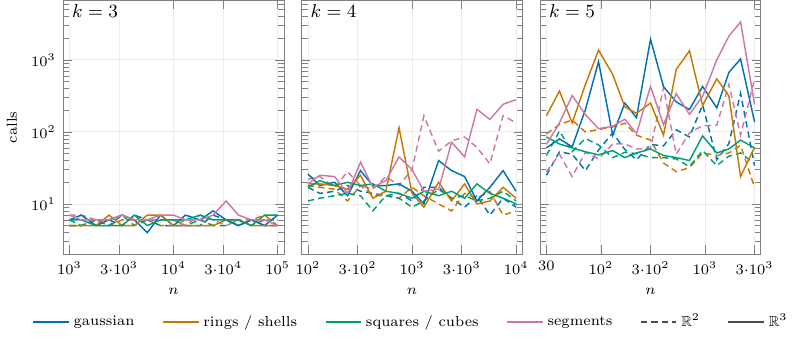}
  \caption{Number of recursive calls against $n$ with $h=k$ planted clusters, in~$\R^2$ and~$\R^3$, median over five instances.}
  \label{fig:dims-calls}
\end{figure}

\begin{table}[t]
\centering
\caption{Running time in milliseconds with $h=k$ planted clusters in~$\R^2$ and~$\R^3$, median over five instances.
The planar values are those of \cref{tab:runtime}; \emph{rings} and \emph{squares} correspond to \emph{shells} and \emph{cubes}.}
\label{tab:dims}
\small
\setlength{\tabcolsep}{3.5pt}
\begin{tabular}{rr@{\hspace{1.2em}}rr@{\hspace{1.2em}}rr@{\hspace{1.2em}}rr@{\hspace{1.2em}}rr}
\toprule
$k$ & $n$ & \multicolumn{2}{c}{gaussian} & \multicolumn{2}{c}{rings / shells} & \multicolumn{2}{c}{squares / cubes} & \multicolumn{2}{c}{segments} \\
\cmidrule(l{1em}r){3-4} \cmidrule(l{1em}r){5-6} \cmidrule(l{1em}r){7-8} \cmidrule(l{1em}r){9-10}
 & & $\R^2$ & $\R^3$ & $\R^2$ & $\R^3$ & $\R^2$ & $\R^3$ & $\R^2$ & $\R^3$ \\
\midrule
2 & $10^4$ & 4.0 & 4.6 & 5.7 & 19 & 4.7 & 6.3 & 4.8 & 14 \\
 & $10^5$ & 41 & 86 & 52 & 598 & 37 & 83 & 38 & 379 \\
 & $10^6$ & 565 & 2\,088 & 583 & 20\,101 & 457 & 1\,372 & 484 & 5\,926 \\
\addlinespace
3 & $10^3$ & 0.9 & 1.6 & 1.6 & 2.3 & 1.2 & 1.5 & 2.0 & 2.7 \\
 & $10^4$ & 8.6 & 16 & 15 & 31 & 10 & 21 & 13 & 44 \\
 & $10^5$ & 101 & 236 & 114 & 1\,457 & 114 & 338 & 104 & 1\,289 \\
\addlinespace
4 & $10^2$ & 0.5 & 1.5 & 0.7 & 1.1 & 0.4 & 0.8 & 0.6 & 0.8 \\
 & $10^3$ & 2.3 & 4.8 & 4.3 & 6.9 & 2.2 & 3.7 & 4.8 & 6.5 \\
 & $10^4$ & 18 & 39 & 33 & 91 & 22 & 38 & 98 & 600 \\
\addlinespace
5 & 30 & 0.2 & 0.7 & 0.7 & 2.5 & 0.5 & 1.0 & 0.2 & 0.9 \\
 & 300 & 3.3 & 303 & 3.8 & 49 & 2.2 & 8.0 & 3.5 & 25 \\
 & 3\,000 & 17 & 100 & 15 & 67 & 17 & 33 & 58 & 116 \\
\bottomrule
\end{tabular}

\end{table}

\Cref{tab:dims,fig:dims-time} compare the running times with $h=k$ to those in the plane, and \cref{fig:dims-calls} compares the numbers of recursive calls.
Least-squares fits on logarithmic scales give growth rates of about $n^{1.32}$, $n^{1.22}$, $n^{1.01}$, and $n^{1.00}$ for $k=2,3,4,5$.
With $n=100$, the median running time for $k=5$ is between $1.3$ and $13$\,ms, and for $k=4$ and $k=5$ it is $8.9$ and $46$ times that for $k=2$ (geometric means over the families).
For $k=2$, the recursive calls are the root and one call for each optimal cluster with at least two points, so the median is three.
For $k=3$ and $k=4$, the number of recursive calls is about the same as in the plane (median ratios $1.0$ and $1.4$ over the families and~$n$), although a support set can have four points instead of three; for $k=5$, it is larger, with a median ratio of $2.4$ and a wide spread.
A call takes about $1.5$ to $2$ times as long as in the plane, mostly because of the sweeps that compute the minimum enclosing balls of prefixes and suffixes, in the base case and in the other calls.
Their recomputations take time linear in the number of points not skipped, instead of in the size of a convex hull.
The slowdown is largest for $k=2$, where these sweeps take almost all of the time, and for $k=5$, where the calls are also more numerous; for $k\le3$ it is largest on \emph{shells} and \emph{segments}, where almost every new point changes the minimum enclosing ball.
So these sweeps are where a faster implementation would help most.

\begin{figure}[t]
  \centering
  \includegraphics{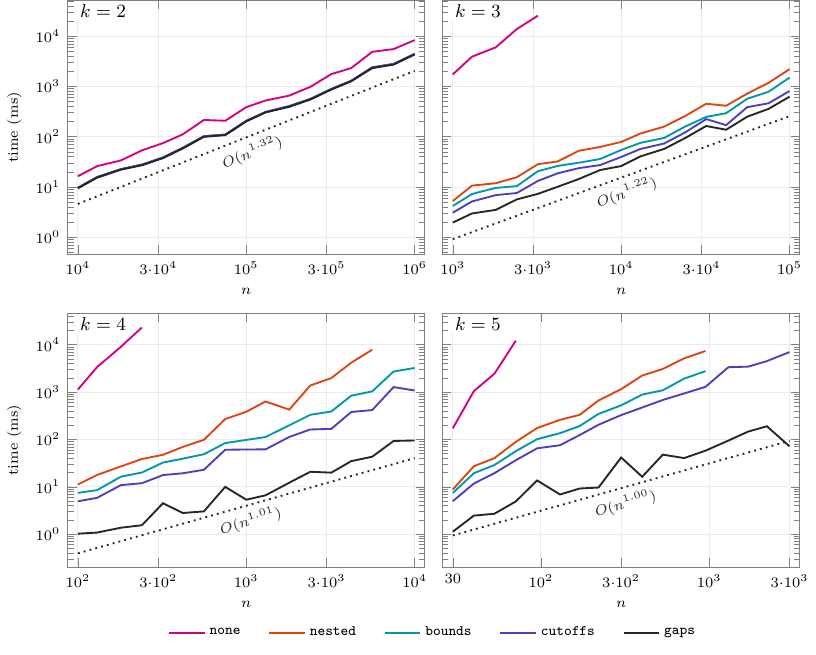}
  \caption{Running time in~$\R^3$ against $n$ for each pruning level with $h=k$, as in \cref{fig:pruning}.}
  \label{fig:pruning3d}
\end{figure}

For $k\ge3$, the pruning levels are ordered as in the plane (\cref{fig:pruning3d}): at the largest $n$, \texttt{cutoffs} takes $1.3$, $11$, and $98$ times as long as \texttt{gaps} for $k=3,4,5$, \texttt{bounds} takes $2.4$ and $34$ times as long for $k=3,4$, and \texttt{nested} takes $3.5$ times as long for $k=3$.
For $k=2$, \texttt{nested}, \texttt{bounds}, and \texttt{cutoffs} are within $1\%$ of each other, and \texttt{gaps} within $3\%$, but the level \texttt{none} takes between $1.5$ and $2.1$ times as long as \texttt{cutoffs}, because its base case does not stop the sweeps once the radius reaches the best value found so far.

\FloatBarrier

\bibliography{refs}

\section*{AI Statement}

This paper was developed with substantial use of the large language model Claude (Anthropic).
The model was used to survey the literature, find and write the proofs, implement the algorithm, run the computational experiments, draw the figures, and draft the text.
The authors checked all results and take full responsibility for the content.

\end{document}